\documentclass[12pt]{iopart}

\usepackage{iopams}
\usepackage{amssymb}
\usepackage{graphicx}
\graphicspath{{./}{figures/}}
\usepackage{bm}                 %
\usepackage{url}
\usepackage{dcolumn}            %
\usepackage[normalem]{ulem}     %
\usepackage{datetime}
\usepackage{float}
\usepackage{placeins}
\usepackage{xcolor}
\usepackage{pgfplots}
\pgfplotsset{compat=1.16}

\renewcommand{\v}[1]{\boldsymbol{#1}}

\def\kzero{{\v k}_0}
\def\kf{{\v k}_f}
\def\ks{{\v k}_s}
\def\rf{{\v r}_f}
\def\rs{{\v r}_s}

\newcommand{\bra}[1]{\langle #1|}
\newcommand{\ket}[1]{|#1\rangle}
\newcommand{\ip}[2]{\langle #1|#2\rangle}

\def\half{\frac{1}{2}}

\newcommand{\quotes}[1]{\lq\lq #1\rq\rq}

\def\ie{i.~e.~}

\def\etal{{\it et al}\ }

\def\P{Peterkop }

\begin{document}
\title{The electron and positron impact ionization of neutral atoms}

\author{Colm T Whelan}
\address{Physics Department, Old Dominion University, Norfolk, Virginia, USA}
\ead{cwhelan@odu.edu}
\vskip 1.75 em

\begin{abstract}

Triple differential cross sections (TDCS) are presented for the electron and
positron impact ionization of atomic hydrogen and argon. Calculations
are carried out in the first Born approximation, where the TDCS is identical for
positrons and electrons, and in the distorted wave Born approximation (DWBA); each is then corrected for post-collision interaction (PCI) between the scattered projectile and the ejected electron
using a classical treatment that starts from a reaction zone, which is fixed by a single prescription with no adjustable parameters. The classically corrected DWBA, which includes distortion and, for electrons, exchange, is our best estimate of the TDCS.
\end{abstract}


\maketitle

\section{Introduction}
\label{sec:intro}
In a coincidence  experiment a projectile of known momentum ionizes a
target and both outgoing particles are detected with their energies and
angles resolved.  Such measurements are kinematically complete and have long
been the most detailed probe of few-body Coulomb dynamics in atomic
collisions  where the incoming projectile is an electron or photon \cite{whelan12a, stefani99}. Replacing the electron by a positron
changes the sign of the projectile's interaction with both the target
nucleus and the ejected electron, while removing exchange. Comparing the two
projectiles at the same kinematics therefore offers a way to separate
interactions that cannot be isolated with either alone. %

Advances in positron beam technology, in particular buffer-gas trapping and brightness-enhanced, energy-tunable beams \cite{surko05,laricchia08,danielson15,hugenschmidt16,fajans20}, together with improved detection, mean that coincidence measurements with positrons are no longer a distant prospect. Triply differential ($e^+,e^+e^-$) cross sections, which could only have been dreamed of a few years ago, have now  begun to be measured for atoms and molecules \cite{otranto10,gavin17,dubois21,dubois23}. For argon at 200 eV the early measurements \cite{otranto10,dubois21} suggest
that the electron and positron TDCS differ substantially in absolute size,
which makes a theory that gives the absolute size reliably for both
projectiles essential. In this paper we consider how post-collision interaction (PCI) and exchange contribute to the shape and absolute size of the triple differential cross section (TDCS).

The theory of electron impact ionization has advanced a great deal since the
review of Byron and Joachain \cite{byron89}. For one- and two-electron targets,
non-perturbative methods such as convergent close-coupling (CCC) now give
converged TDCS in good agreement with absolute measurements \cite{bray12}, and
experiments have moved on to multiple-coincidence techniques in which the momenta
of all fragments are determined, see for example the review \cite{ullrich03}
and \cite{dorn23}. For many-electron targets the position is less complete. In
the CCC treatment of the heavier noble gases the outer $p^6$ shell is kept in a
frozen core, so that the ejection of a $p$ electron cannot at present be
described \cite{stevenson09}; CCC calculations for positron scattering on neon
and argon give elastic, total and integrated ionization cross sections
\cite{fursa12,mori24}, but not differential ionization cross sections. For
positron impact ionization of argon the methods in use for the TDCS are
perturbative, and a simple and transparent way of including the final-state
interaction for both projectiles on the same footing is needed.

For many-electron targets several other methods are now in use. In the
three-body distorted wave (3DW) approach of Madison and co-workers, and in the
continuum distorted wave eikonal initial state (CDW-EIS) approximation, the
electron--electron interaction in the final state is included at the level of
the wavefunction through a Coulomb (Kummer) function of the relative
coordinate; in the hybrid DWB1-RM and DWB2-RM methods the ejected electron and
the residual ion are described by an R-matrix (close-coupling) calculation
and the projectile in first or second order \cite{stevenson05}, and the B-spline
R-matrix (BSR) method with pseudostates treats ionization of Ar(3p)
non-perturbatively \cite{zatsarinny12}. For electron impact on argon these
have been compared with absolute measurements at intermediate and low
energies \cite{ren11,ren12,ren16}: the shapes are often well described, but
the methods still differ among themselves in absolute magnitude. For positron
impact on argon only a few calculations of the triple differential cross
section exist \cite{otranto10,campeanu21}.

\begin{figure}
\centering
\includegraphics[scale=0.4]{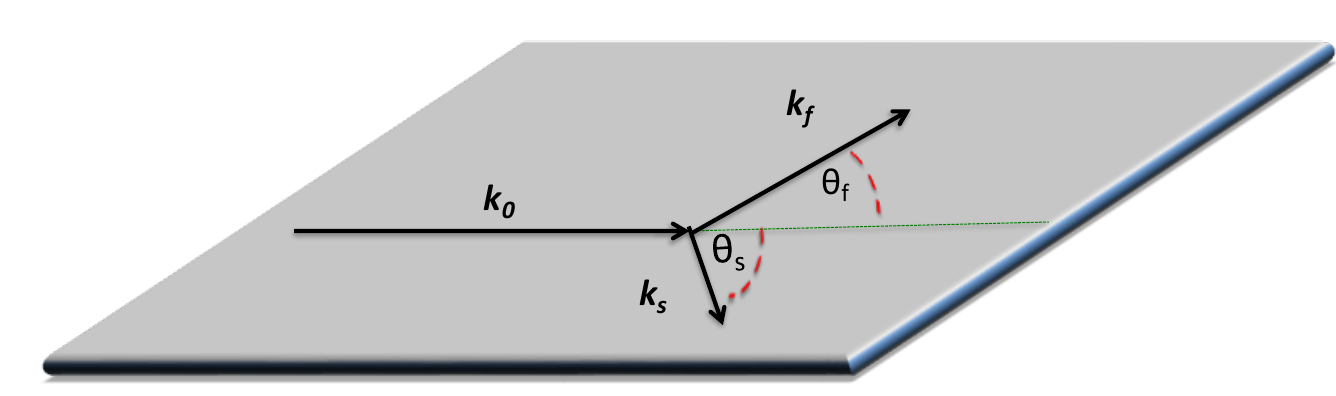}
\caption{ \label{cagnew} Coplanar asymmetric geometry.  The fast incoming projectile ($e^-$ or $e^+$) has momentum $\kzero$ and energy $E_0$ and the two final state particles are detected at angles $\theta_f,\theta_s$. All three particles are restricted to the plane. It is assumed that $k_f\gg k_s$.}

\end{figure}

In all  coincidence experiments the choice of kinematical  arrangement determines which physical effects are likely to dominate.
Here we restrict ourselves to coplanar asymmetric geometry, figure~\ref{cagnew}, where
a  \quotes{fast} projectile of momentum $\kzero$ and energy $E_0$  impinges on a target atom  and ionizes it.  The \quotes{slow} ejected electron and  the scattered projectile are detected with their angles and energies resolved.  The advantages  of our  choice are  that to first order the  TDCS will be the same for both positrons and electrons  and the TDCS will be   symmetric about the direction of momentum transfer; a deviation from this symmetry will be a clear indication of  higher order interactions. Further this geometry  is experimentally convenient because the absolute size of the cross section is larger, mitigating to some degree the challenges in performing coincidence experiments with antimatter.

Our primary theoretical tool is the distorted wave Born approximation (DWBA). In reality the  DWBA  method  refers to an approach which encompasses a range of approximations. The key features are that the projectile-electron interaction  occurs once and the  wavefunctions of the incoming and outgoing  electrons are calculated in \quotes{distorting potentials}. The general theory for including distorting potentials is given in \cite{ctw93}.
There is quite a deal of freedom in the choice of these potentials; typically the potentials represent elastic scattering in the static-exchange potentials of the atom or ion but other effects such as target polarization have been included \cite{roder94} to good effect. For the present discussion its primary advantage is that exchange effects can be effectively \quotes{switched} on and off at will. 

One effect the DWBA does not include is the post-collision
interaction between the scattered projectile and the ejected electron.
For electrons it is repulsive and pushes the ejected electron away from the
projectile; for positrons it is attractive and draws the electron towards
the positron, leading at equal velocities to electron capture to the
continuum. In the first Born approximation, where the projectile is a plane
wave, the TDCS is the same for both projectiles and contains no PCI at all. 

DWBA calculations have been performed \cite{campeanu21}  which  include the projectile's interaction
with the atom and ion but still treat the projectile--electron interaction
only once. PCI has been added through multiplicative factors: the
Gamow factor \cite{ctw93} or the Ward--Macek factor
\cite{ward94,ward14}. Neither factor is normalized; the Ward--Macek factor
rests on Wannier-type threshold assumptions that do not hold for positrons,
and the positron Gamow factor diverges when the two particles leave in the
same direction.

An alternative, proposed by Popov and Benayoun \cite{popov81} and developed by Klar and collaborators
\cite{klar86}, is to treat the ionizing step quantum mechanically inside a
small reaction zone and the subsequent escape classically. The measured
energies and angles are then not those at which the ionization amplitude
should be evaluated: the outgoing particles exchange energy and angular
momentum on their way from the zone to the detectors. In \cite{klar86} these
changes were computed to first order along unperturbed trajectories. In
earlier work on atomic hydrogen \cite{campeanu22} we found that this classically corrected
first Born approach gives better agreement with the shape and absolute size
of the measured TDCS than either multiplicative factor.

A different route is to build the final-state interaction into the final-state
wavefunction. The three-Coulomb (3C) wavefunction of Brauner, Briggs and Klar
\cite{bbk}, a product of the three two-body Coulomb waves, is asymptotically
exact and contains PCI; it was applied to the ionization of hydrogen by both
electrons and positrons, and in asymmetric geometry it reproduces well the
positions of the binary and recoil peaks measured by Ehrhardt \etal
\cite{ehrhardt86}. These shifts are largely a post-collision effect
\cite{ctw93}. The ionization matrix element, however, is
dominated by the region close to the target, far from the asymptotic region in
which the 3C function is exact \cite{curran91}. When the measured relative
normalization of the data at different scattering angles is respected, the 3C
TDCS shows significant discrepancies with experiment, and at 150 eV it lies
about 30\% below the absolute measurements at $E_s=10$ eV \cite{curran91}.

By contrast, the coupled-pseudostate (close-coupling) approach to ionization
pioneered by Curran and Walters \cite{curran87}, in which the interaction
between the two electrons is carried implicitly by a pseudostate expansion of
the full scattering wavefunction, was found in \cite{curran91} to be in very
good agreement with the Ehrhardt measurements at 150 eV, and consistent with
their absolute normalization at all three ejected energies.
Since the difference between electron and positron impact appears in the
absolute size of the TDCS as well as in its shape, we prefer an approach in
which the absolute size is fixed by a well understood ionization amplitude and
PCI is added separately and explicitly.

In this paper we extend the reaction-zone approach in two ways. First, we
replace the first-order treatment by the exact classical motion of the two
light particles in the field of the ion. We pose the problem as a boundary
value problem between the reaction  zone and the detectors, which removes the
ambiguity of integrating backward from asymptotic data. Second, we apply the method to
electron and positron impact on neutral  atoms, with the ionization
amplitude calculated in different variants of the DWBA.
We compare four approximations: the first Born approximation (Born), the
distorted wave Born approximation (DWBA), and each of these evaluated at the
reaction-zone values given by the classical correction (the classically
corrected Born and classically corrected DWBA).

The differences between the Born and DWBA arise from the distortion of the projectile and ejected-electron waves; %
the exchange amplitude changes the electron TDCS by less than 0.5\% for argon at 200 eV, although the choice of local exchange potential for the slow ejected electron changes its absolute size by up to a factor of two (section~\ref{sec:validity}).%
 Since the first Born amplitude is the same for electrons and positrons, any difference between the two projectiles in the classically corrected Born results arises from PCI alone. The classically corrected DWBA is our best estimate of the actual TDCS that would be seen in experiments.
We test our classical correction against the results of \cite{klar86} for helium, and then apply it to electron and positron impact on hydrogen, where well established absolute experimental data are available for electrons.
After that we consider an argon target, chosen because of current experimental interest \cite{dubois21}.
Atomic units are used
throughout unless stated otherwise, and we use the notation of
\cite{notation}.

\section{Theory}
\label{sec:theory}

\subsection{Distorted wave and first Born approximations}
\label{sec:dwba}

The DWBA has been applied to electron impact ionization for quite some time, the first detailed account being given in
\cite{madison77}; the version we  use  here  is, in essential features, the same with some refinements. For a full discussion of the approximation, its strengths, weaknesses and our  computational  implementation see
\cite{jr96}.   
For the electron impact  ionization of the $n,l$ orbital  of a closed shell  atom the TDCS, after summing over all final and averaging over all initial spin states, is given by
\begin{equation}\label{dwba3a}
\frac{d^3{\sigma^{DWBA}}}{d\Omega_f d\Omega_s dE_s} =
2(2\pi)^4\frac{k_f k_s}{k_0}
\sum\limits_{m=-l}^{l}\left[|f_{nlm}|^2+|g_{nlm}|^2-{\rm Re}(f_{nlm}^*g_{nlm})\right],
\end{equation}
where
\begin{eqnarray}\label{dwba4}
f_{nlm}(\kf,\ks)
&=&\bra{\chi^-(\kf,\rf)\chi^-(\ks,\rs)}
\frac{1}{|\rf-\rs|}\ket{\chi_0^+(\kzero,\rf)\psi_{nlm}(\rs)},\nonumber\\
g_{nlm}(\kf,\ks)
&=&\bra{\chi^-(\kf,\rs)\chi^-(\ks,\rf)}\frac{1}{|\rf-\rs|}\ket{\chi_0^+(\kzero,\rf)\psi_{nlm}(\rs)}.
\end{eqnarray}
 $\chi_0^+$ and $\chi_f^-$ are distorted waves calculated in the static-exchange potential of the atom, and
$\chi_s^-$ is calculated in the static-exchange potential of the ion
and then orthogonalized to $\psi_{nlm}$. These are normalized to a delta function, \ie
\begin{equation}
\ip{\chi^\pm(\v{k},\v{r})}{\chi^\pm(\v{k'},\v{r})}=\delta(\v{k}-\v{k}').
\end{equation}
In  our  DWBA calculations, the full non-local exchange potential is not used but rather a localized version \cite{jr96, fur73, rilley75,martinez08,bransden76} is employed. Its use greatly simplifies the static exchange calculations in that one
needs only solve differential equations  rather than  integro-differential equations. 
Because we treat each of the exiting electrons as moving in the field of a spin $\half$  ion there  is an inherent  ambiguity  in the choice of exchange potential in the final channels; we could choose it to be singlet or triplet \cite{curran87,jr96}. 
For most energies there is little or no  difference between results calculated with the singlet or triplet potentials \cite{jr96, bransden76} but at very low energies there is a  weakness in the singlet form: for some energies it can become complex. A method has been proposed in \cite{rilley75} to make the potential real again if this happens but this method results in a discontinuous singlet potential and generally gives results in poorer agreement with experiment than the equivalent triplet calculation, see \cite{jr96}.
One way to avoid this problem is to use the \quotes{average} potential \cite{fur73,martinez08,jr96} when the ejected electron energy becomes too small.
In the calculations reported here we use the spin singlet local exchange potential for the slow ejected electron; for positron impact there is in any case no ambiguity.
The atomic wave functions play an explicit role  in (\ref{dwba4}) and implicitly in the calculation of the static exchange potentials. For most energies and kinematics the TDCS is not overly sensitive to wavefunction effects in calculating
the static-exchange potentials. However, for the particular case we are interested in here, $(e,2e)$ on argon at an impact energy of 200~eV, there is evidence of an unexpected sensitivity \cite{biava02,stevenson05}. This is more clearly seen in the absolute size of the cross section.
In our calculations we use the Hartree--Fock orbitals given in \cite{hf}.
In the electron case exchange occurs both in the calculation of the distorted waves  and  the amplitude $g$; for the positron, exchange only occurs in the calculation of the distorted wave for the ejected electron. If we  neglect  the exchange amplitude $g$, and replace both $\chi^+_0$ and $\chi^-_f$ by plane waves, we have the first Born approximation.
For atomic hydrogen the issue of the choice of exchange potential arises only for scattering from the neutral atom,
since the ion is just a proton. In this case
some of the ambiguity can be avoided if we follow \cite{jr96} and take
\begin{eqnarray}\label{jensa}
\frac{d^3{\sigma^{DWBA}}}{d\Omega_f d\Omega_s dE_s} =\frac{(2\pi)^4k_fk_s}{k_0}\left[\frac{3}{4}|f^t-g^t|^2+\frac{1}{4}|f^s+g^s|^2\right]
\end{eqnarray}
where the superscripts $s$ and $t$ label the singlet and triplet amplitudes,
calculated with the corresponding local-exchange distorting potentials.
It is a peculiarity of the DWBA that it gives different direct and exchange amplitudes for the singlet and triplet wavefunctions; this would not be the case had we used exact wavefunctions.
Consider the special case of the DWBA where the incident and scattered projectile waves are replaced by plane waves and the exchange amplitude is neglected.
\begin{eqnarray}\label{pw1}
\chi^-(\kf,\rf)&\rightarrow&\frac{1}{(2\pi)^{3/2}}e^{i\kf.\rf}\nonumber\\
\chi_0^+(\kzero,\rf)&\rightarrow&\frac{1}{(2\pi)^{3/2}}e^{i\kzero.\rf}
\end{eqnarray}
If, in addition, the static potential of the ion is just the Coulomb potential of the proton, (\ref{jensa}) reduces to the regular first Born approximation (FBA).
The TDCS for the first Born approximation   is symmetric about the direction of momentum transfer and a deviation from this is a clear signal that there are pre- or post-collision effects which invalidate the choice of plane waves for the incident and scattered particles.

\section{Classical correction from a reaction zone}
\label{sec:classical}

\subsection{First-order treatment}
\label{sec:firstorder}

Following \cite{klar86}, the ionizing collision is taken to be impulsive and
confined to a small reaction zone, inside which the first Born (or DWBA)
amplitude is adequate. Outside it the scattered projectile and the ejected
electron move classically under their mutual interaction and that of the
residual ion, and these post-collision forces change their energies and
directions between the zone boundary ($t=0$) and the detectors ($t=\infty$).
In polar coordinates $(r_i,\theta_i)$ in the scattering plane, with radial
momenta $p_i$ and angular momenta $L_i$ ($i=f,s$), the Hamiltonian is
\begin{equation}
H=\frac{1}{2}\left(p_f^2+p_s^2+\frac{L_f^2}{r_f^2}+\frac{L_s^2}{r_s^2}\right)
 -(-1)^p V(r_f)-V(r_s)+\frac{(-1)^p}{r_{sf}},
\end{equation}
with $p=0$ for electron and $p=1$ for positron impact, $V(r)\to Z/r$ at large
$r$, and $r_{sf}^2=r_s^2+r_f^2-2r_sr_f\cos\chi$, $\chi=\theta_s+\theta_f$.
Because the first Born amplitude treats the projectile as free and the
ejected electron as moving in the ionic field, the energies entering it are
\begin{equation}
E_f=\frac{1}{2}\left(p_f^2+\frac{L_f^2}{r_f^2}\right),\qquad
E_s=\frac{1}{2}\left(p_s^2+\frac{L_s^2}{r_s^2}\right)-V(r_s),
\end{equation}
which are constant in the absence of PCI. To first order the trajectories are
taken unperturbed: $r_f(t)=r_f(0)+k_ft$ with $k_f=\sqrt{2E_f(\infty)}$, and
$r_s(t)$ the radial Coulomb orbit $\frac{1}{2}\dot r_s^2-Z/r_s=\frac{1}{2}k_s^2$
from $r_s(0)$, with $\chi$ held fixed. Integrating $\dot E_i$ and
$\dot\theta_i$ along them gives
\begin{eqnarray}
E_f(0)&=&E_f(\infty)+(-1)^p\frac{Z}{r_f(0)}
 -(-1)^p\int_0^\infty\!dt\,\dot r_f\,\frac{r_f-r_s\cos\chi}{r_{sf}^3},\\
E_s(0)&=&E_s(\infty)-(-1)^p\int_0^\infty\!dt\,\dot r_s\,\frac{r_s-r_f\cos\chi}{r_{sf}^3},\\
\theta_i(0)&=&\theta_i(\infty)-(-1)^p\sin\chi\int_0^\infty\!\frac{dt}{r_i^2}
 \int_0^t\!dt'\,\frac{r_sr_f}{r_{sf}^3},\qquad i=f,s.
\end{eqnarray}
The corrected cross section is the first Born TDCS evaluated at the
zone values $(E_f(0),E_s(0),\theta_f(0),\theta_s(0))$. The two radii $r_f(0)$ and
$r_s(0)$ are parameters of the model; for helium at 600 eV \cite{klar86}
used $r_f(0)=3.5$ and $r_s(0)=0.4$ and found the TDCS only weakly
dependent on them; at lower energies this is no longer so (section~\ref{sec:rf0}).

\subsection{Exact classical trajectories}
\label{sec:exact}

The first-order treatment of \cite{klar86} evaluates the energy and angular
shifts along unperturbed trajectories: a straight line for the fast particle
and a radial Coulomb orbit for the slow electron. Here we replace this by the
exact classical motion of the two light particles in the field of the
residual ion, which we take to be infinitely heavy and of charge $Z=1$. With
the projectile charge $q=-1$ for electrons and $q=+1$ for positrons
(so that $q=(-1)^{p+1}$ in the notation of section~\ref{sec:firstorder}), the
equations of motion are
\begin{eqnarray}
\ddot{\bi r}_f &=& qZ\,\frac{{\bi r}_f}{r_f^3}
  - q\,\frac{{\bi r}_f-{\bi r}_s}{|{\bi r}_f-{\bi r}_s|^3}, \\
\ddot{\bi r}_s &=& -Z\,\frac{{\bi r}_s}{r_s^3}
  + q\,\frac{{\bi r}_f-{\bi r}_s}{|{\bi r}_f-{\bi r}_s|^3},
\end{eqnarray}
which conserve
\begin{equation}
E=\frac{1}{2}\dot{\bi r}_f^2+\frac{1}{2}\dot{\bi r}_s^2
  +\frac{qZ}{r_f}-\frac{Z}{r_s}-\frac{q}{|{\bi r}_f-{\bi r}_s|}.
\end{equation}
If both particles start in a plane containing the ion with velocities in that
plane, all forces lie in the plane and the motion stays coplanar. The
coplanar restriction is therefore exact, and the problem reduces to eight
first-order equations. These are integrated with the explicit eighth-order
Runge--Kutta method DOP853 of Hairer and Wanner \cite{hairer93} at a relative
tolerance of $10^{-12}$; the total energy is conserved to better than
$10^{-10}$ a.u.

\paragraph{Fixing the trajectory.}
The measured quantities $(E_f,E_s,\theta_f,\theta_s)$ fix the asymptotic
momenta but not the asymptotic positions, so they do not by themselves define
a classical trajectory. A natural first attempt is to place both particles on
their detection rays at a common large time and integrate backward until the
slow electron reaches the reaction zone. Because of the long-range Coulomb
interactions this is not well defined: the slow electron's arrival is delayed
by a term growing like $\ln R$ with the starting distance $R$. For the helium
case below at $\theta_s=120^\circ$, stopping at $r_s=\langle r\rangle_{1s}$,
the fast electron's energy shift comes out as 20, 46 and 331 eV for
$R=10^3$, $10^4$ and $10^5$ a.u.

We therefore impose the boundary condition at the reaction zone, as in
\cite{klar86}, with the zone defined in section~\ref{sec:zone}. The
trajectory is integrated forward from the zone until the particles are
effectively free, and the four zone values are adjusted by Newton iteration
until the asymptotic energies and angles equal the measured ones. Klar's
first-order shifts provide the starting guess, and the iteration converges in
two steps.

\paragraph{Test: helium at 600 eV.}
For the kinematics of figure 2 of \cite{klar86} (He, $E_0=600$ eV,
$E_s=5$ eV, $\theta_f=4^\circ$, $r_f(0)=3.5$, $r_s(0)=0.4$, unscreened ion),
our implementation of the first-order formulae reproduces Klar's results.
The energy shifts vanish at $\theta_s=79^\circ$ and $273^\circ$, compared
with his $78^\circ$ and $274^\circ$, and the bending of the slow electron's
trajectory vanishes at $176^\circ$ and $356^\circ$. Table~\ref{tab:he600}
compares these with the exact classical results.

\begin{table}
\caption{\label{tab:he600}Shifts from detector to reaction zone,
$\Delta X = X(0)-X(\infty)$, for electron impact on He at $E_0=600$ eV,
$E_s=5$ eV, $\theta_f=4^\circ$, $r_f(0)=3.5$, $r_s(0)=0.4$. Exact: full
classical trajectories. FO: first order \cite{klar86}. Energies in eV.}
\begin{indented}
\item[]\begin{tabular}{@{}rrrrrrr}
\br
$\theta_s$ & \centre{2}{$\Delta E_f$} & \centre{2}{$\Delta E_s$} & \centre{2}{$\Delta\theta_s$ (deg)}\\
 & Exact & FO & Exact & FO & Exact & FO\\
\mr
  0 & $-3.46$ & $-3.42$ &  2.46 &  2.42 & $-0.30$ & $-0.32$\\
 60 & $-1.05$ & $-0.92$ &  0.64 &  0.56 & $-2.85$ & $-2.85$\\
120 &  1.38 &  1.42 & $-0.90$ & $-0.92$ & $-1.67$ & $-1.63$\\
180 &  2.04 &  2.05 & $-1.24$ & $-1.25$ &  0.12 &  0.12\\
240 &  1.16 &  1.21 & $-0.78$ & $-0.80$ &  1.90 &  1.86\\
300 & $-1.48$ & $-1.35$ &  0.95 &  0.86 &  2.80 &  2.82\\
\br
\end{tabular}
\end{indented}
\end{table}

At this energy the first-order theory is accurate. The exact energy shifts
differ from it by at most 0.13 eV and the angular shifts by at most
$0.08^\circ$, and the zeros of the energy shift move only to $81^\circ$ and
$271^\circ$. The fast particle's angle changes by less than $0.1^\circ$. For positron impact the shifts are
essentially the mirror image ($\Delta E\to-\Delta E$, $\Delta\theta\to-\Delta\theta$),
and the shooting converges at all angles, since at $E_s=5$ eV and
$E_f\approx570$ eV the two particles never move together. We expect the exact
treatment to matter at lower impact energies and, for positrons, near
$\theta_s\approx\theta_f$ with $k_f\approx k_s$.

\subsection{Definition of the reaction zone}
\label{sec:zone}
The reaction zone is specified by two radii and a launch condition, which
together fix the initial conditions of every classical trajectory:
\begin{enumerate}
\item The ion is a fixed point charge $Z=1$ at the origin; no screening is
included outside the zone, as in \cite{klar86}; the effect of screening
is examined in section~\ref{sec:argon}.
\item At $t=0$ the ejected electron is at $r_s(0)=\langle r\rangle_{nl}$, the
mean radius of the ionized orbital, evaluated with the Hartree--Fock orbitals
of \cite{hf}.
\item At the same instant the projectile is at $r_f(0)$, defined as the
distance it has travelled when the ejected electron reaches $r_s(0)$, both
particles having left the nucleus together and moved radially outward in the
field of the ion alone:
\begin{equation}
\int_0^{r_f(0)}\frac{dr}{\sqrt{k_f^2+2Z/r}}
=\int_0^{r_s(0)}\frac{dr}{\sqrt{k_s^2+2Z/r}},
\label{eq:rf0}
\end{equation}
with $k_i$ the detected momenta. In the cases considered below this gives
values close to the range $1/K$ of the first Born interaction, $K$ being the
momentum transfer, and to the value $r_f(0)=3.5$ chosen empirically for
helium in \cite{klar86}. We use the electron-impact value of $r_f(0)$ for
both projectiles, so that the two start from the same zone.
\item Both particles leave radially ($L_f(0)=L_s(0)=0$) along the directions
$\theta_f(0)$ and $\theta_s(0)$, with zone energies $E_f(0)$ (kinetic) and
$E_s(0)=\frac{1}{2}\dot r_s^2-Z/r_s(0)$, the energies that label the plane
wave and the Coulomb wave in the Born amplitude.
\end{enumerate}
The reaction zone, and in particular $r_f(0)$, is therefore fixed by three
choices, made once and used throughout: (a) the ejected electron starts at
$r_s(0)$, the mean radius of the ionized orbital; (b) both particles leave
the nucleus together, moving radially in the field of the residual ion, which
with the detected momenta fixes $r_f(0)$ through equation~(\ref{eq:rf0});
(c) for positron impact the electron-impact $r_f(0)$ is used, so that both
projectiles start from the same reaction zone. The resulting values are
$r_f(0)=3.54$ a.u.\ for hydrogen at 250 eV, and for argon $3.64$ a.u.\ at
200 eV with $E_s=5$ eV, $3.76$ a.u.\ at 200 eV with $E_s=3.1$ eV and
$7.96$ a.u.\ at 1000 eV with $E_s=5$ eV. The TDCS is sensitive to $r_f(0)$
(table~\ref{tab:arrf0}), but $r_f(0)$ is never treated as a free parameter.
No parameter in the classical correction is adjusted to fit experiment; the
same prescription is used for every target, energy and projectile in this
paper.
The prescription follows from the physical picture rather than from fitting:
$r_s(0)$ is a property of the target orbital alone, and the equal-time rule
expresses the assumption that the ionizing collision is impulsive, both
particles leaving the interaction region together. It reproduces the
first-order shifts of Klar \etal \cite{klar86} for helium (table~\ref{tab:he600}),
and the sensitivity of our results to a $\pm30\%$ change in $r_f(0)$ is given in
table~\ref{tab:arrf0}.

The equal-time rule can be stated more physically. In the first Born
approximation the projectile interacts with the target only through the
momentum transfer, and the ionization amplitude is built up over a region of
size $\sim1/K$ about the nucleus; the ejected electron, for its part, is
created in the region occupied by the bound orbital, of size $\langle
r\rangle_{nl}$. The collision is fast: the fast particle crosses a region of
size $\langle r\rangle_{nl}$ in a time $\langle r\rangle_{nl}/k_f$, which is
short compared with the time $\langle r\rangle_{nl}/k_s$ the slow electron
needs to leave it. The two particles therefore start their post-collision
motion at essentially the same instant and from the same region, and the only
question is where the fast particle is when the slow one has left the
interaction region. Equation~(\ref{eq:rf0}) answers this by letting both move
radially outward in the field of the ion from a common origin. It is the
simplest assumption consistent with an impulsive collision, it uses only the
detected momenta and the orbital, and at 200--250 eV it gives $r_f(0)$
within a few per cent of $1/K$ (for argon at 200 eV, 3.64 against 3.5 a.u.;
for hydrogen at 250 eV, 3.54 against 3.65 a.u.), so that two independent
estimates of the size of the region in which the ionizing interaction acts
agree. At 1 keV the two differ (7.96 against 2.2 a.u.), and there the size of the
correction depends on which is used: with the prescribed value it is a few
per cent, with $1/K$ it remains large. The absence of adjustable
parameters does not remove the model dependence, and we therefore report the
sensitivity of the results to $r_f(0)$ (table~\ref{tab:arrf0} and
section~\ref{sec:rf0}).
The four zone values $(E_f(0),E_s(0),\theta_f(0),\theta_s(0))$ are then
fixed, for each detected point, by requiring that the trajectory reach the
detectors with the measured $(E_f,E_s,\theta_f,\theta_s)$
(section~\ref{sec:exact}). The integration is continued until the slow
electron is at $10^5$ a.u., where the asymptotic energies are formed by adding
the residual Coulomb terms; moving this end point to $10^4$ a.u. changes the
results by about $10^{-4}$ eV.

\paragraph{Quantum and classical descriptions.}
Inside the zone the collision is described by the quantum amplitude, outside
it by classical mechanics, and the matching is made at the level of the
energies and directions of the two particles, not of their wavefunctions.
The classical description of the motion outside the zone is appropriate when
the particles' de Broglie wavelengths are small compared with the distances
over which the forces on them change, and when the Coulomb (Sommerfeld)
parameters are not small. For the fast particle $k_fr_f(0)\approx13$--15 in
all the cases above at 200 and 250 eV, so its motion is classical. For the slow
electron $k_sr_s(0)\approx1$ at $E_s=5$ eV, so it is not yet classical at the
boundary, but its Sommerfeld parameter in the field of the ion is
$Z/k_s=1.65$, and the PCI shifts are accumulated over distances of several
$r_f(0)$, where $k_sr_s\gg1$. The approximation becomes worse as the energy is
lowered, since $k_fr_f(0)$ decreases and the zone grows relative to the
wavelengths; for hydrogen it is 8.7 at 150 eV and 3.1 at 54.4 eV
(section~\ref{sec:lowE}). It also fails
when the scattered positron and the ejected electron leave the zone together
with similar velocities, where the classical solution need not be unique.

\section{Computational details}
\label{sec:computation}
\label{sec:comp}
The first Born TDCS is computed with our distorted wave code
\cite{jr96,whelan12a} (section~\ref{sec:dwba}) run in first Born form. The incident and
scattered projectile are plane waves (all projectile distorting potentials
switched off), so the result is the same for electrons and positrons. The
ejected electron is a distorted wave in the static potential of the ion,
orthogonalized to the bound orbital, and the bound orbitals and potentials are
built from the Hartree--Fock functions of \cite{hf}. Exchange is not
included. The partial-wave sums over the projectile are completed with the
analytic Bethe high-$l$ integrals of \cite{whelan86}. For the PCI-corrected
results the code is run once for each detected angle, with the incident
energy $E_0$ and the zone values $E_f(0)$, $E_s(0)$, $\theta_f(0)$,
$\theta_s(0)$ as input.
In the DWBA calculations the incident and scattered projectile are distorted
waves in the static-exchange potential of the neutral atom (the sign of the
static potential reversed and no exchange for positrons), the ejected
electron moves in the static plus singlet local-exchange potential of the
ion, and for electron impact the exchange amplitude $g$ is included.

\section{Results and discussion}
\label{sec:results}
\subsection{Atomic hydrogen}
\label{sec:hydrogen}
Atomic hydrogen at $E_0=250$ eV, $E_s=5$ eV and $\theta_f=3^\circ$ is the
standard test case for the Ehrhardt asymmetric geometry: the target is
known exactly, and absolute measurements exist for both the binary and the
recoil lobes \cite{ehrhardt86}. 
The first Born approximation fails here in two ways. Its binary peak lies at
the momentum-transfer direction, $\theta_s=52^\circ$, whereas the measured
peak is at $64^\circ\pm5^\circ$; and its recoil peak is about a third too
small and at $232^\circ$ rather than $219^\circ\pm5^\circ$. 
The reaction-zone values were computed as in section~\ref{sec:exact}, with
the ion taken as a bare unit charge. The slow electron leaves from
$r_s(0)=\langle r\rangle_{1s}=1.5$ a.u. and, with the equal-time
prescription of equation~(\ref{eq:rf0}), the fast electron from
$r_f(0)=3.54$ a.u. For the binary peak the shifts are modest: an electron
detected at $\theta_s=60^\circ$ with 5 eV left the zone at $53.8^\circ$
with 5.5 eV. Electrons ejected close to the projectile direction are
strongly affected, being detected with about half their zone energy
($E_s(0)\approx10$ eV at $\theta_s=0^\circ$), while in the recoil lobe the
energy shift is about 1 eV and the angular shift $1^\circ$--$4^\circ$.
\begin{figure}
\centering
\includegraphics{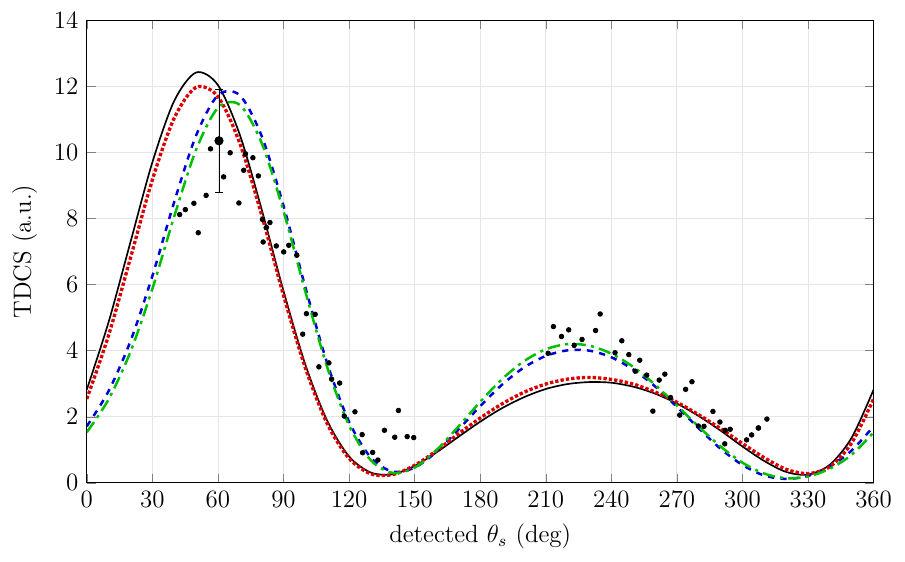}
\caption{\label{fig:h250}TDCS for e$^-$ + H(1s), $E_0=250$ eV, $E_s=5$ eV,
$\theta_f=3^\circ$, as a function of the detected ejection angle $\theta_s$
(convention of figure~\ref{cagnew}). Lines: black solid: first Born; red dotted: DWBA;
blue dashed: first Born with classical correction; green dash-dotted: DWBA with classical correction. Points: absolute measurements of
Ehrhardt \etal \cite{ehrhardt86}; the vertical
bar on the largest point shows an absolute uncertainty of 15\%.}
\end{figure}
\FloatBarrier
Figure~\ref{fig:h250} compares the absolute experimental data of \cite{ehrhardt86} and the first Born TDCS and  DWBA TDCS, each
evaluated with and without the classical correction. In the DWBA the incident and scattered electrons are distorted
by the static-exchange potential of the atom, the ejected electron moves in the potential of the proton,
and the direct and exchange
amplitudes are combined as in (\ref{jensa}). At the detected kinematics the
DWBA differs from the first Born result by only a few per cent. The two
approximations therefore isolate the effect of the classical correction.

The correction moves the binary peak from $52^\circ$ to $65^\circ$
(first Born) and $66^\circ$ (DWBA), and the recoil peak from $232^\circ$
to $224^\circ$ and $223^\circ$. Both now fall within the experimental
uncertainty of the measured peak positions. The recoil peak height rises
from 3.1 to 4.0 a.u. (first Born) and from 3.2 to 4.2 a.u. (DWBA), close to the measured
value of about 4.5 a.u. The binary peak is lowered only
slightly, to 11.9 and 11.6 a.u., against $\approx 10$ a.u. measured. This difference is within the 15\% absolute uncertainty of the data at
the largest point (figure~\ref{fig:h250}); for the normalization of the
measurements see \cite{ehrhardt86} and, for the technique, \cite{jung85}. The classical treatment of the
final-state interaction thus accounts for the angular shifts of both peaks
and for most of the recoil enhancement. The effect of exchange and distortion is small and  is detectable  only in the absolute size of the cross section.
The peak shifts are also reproduced by the 3C calculation of \cite{bbk}; the
present results show that they are accounted for by the classical
post-collision interaction alone, with the absolute size fixed by the first
Born or DWBA amplitude.
\begin{figure}[t]
\centering
\includegraphics[scale=0.5]{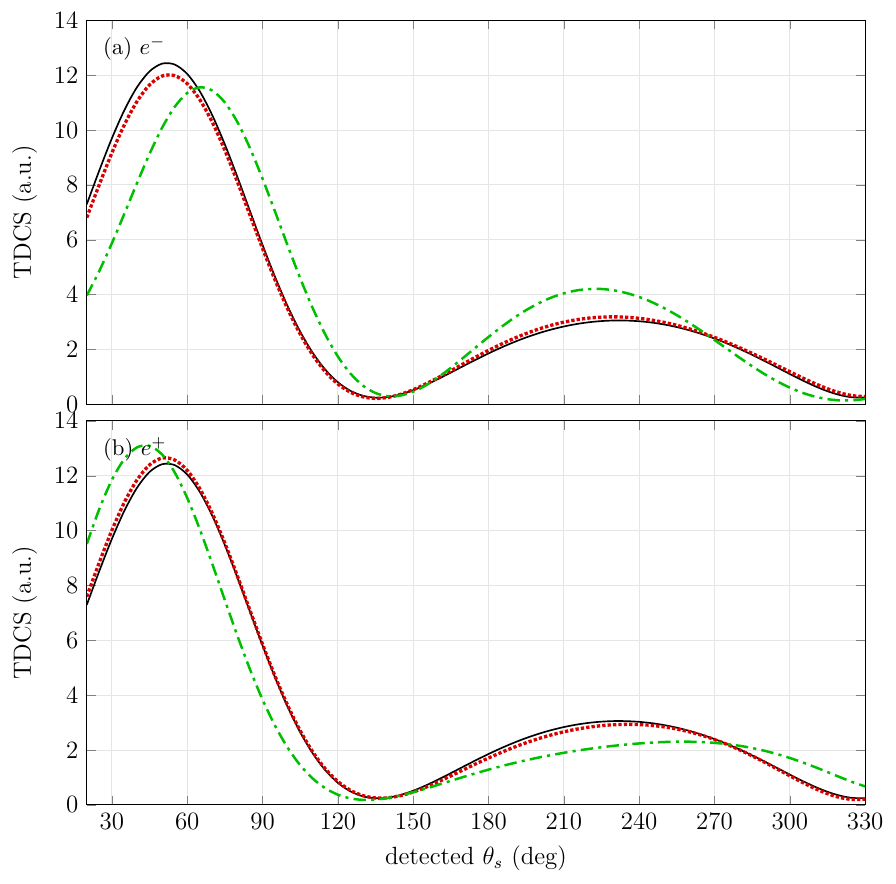}
\caption{\label{fig:h250_ep}TDCS for ionization of H(1s) by (a) electrons
and (b) positrons, $E_0=250$ eV, $E_s=5$ eV, $\theta_f=3^\circ$, as a
function of the detected ejection angle. Black solid: first Born; red dotted:
DWBA; green dash-dotted: DWBA with the classical correction.}
\end{figure}
\FloatBarrier

Figure~\ref{fig:h250_ep} compares electron and positron impact in the same
kinematics. The electron DWBA is the one of figure~\ref{fig:h250}. For
positrons the incident and scattered positron are distorted by the static
potential of the atom with the sign reversed, there is no exchange, and the
ejected electron again moves in the field of H$^+$. The reaction-zone values
come from the same classical calculation, with $r_f(0)=3.54$ a.u.\ and
$r_s(0)=1.5$ a.u. The first Born TDCS, the same for both projectiles, has its
binary peak at $52^\circ$ (12.4 a.u.) and its recoil peak at $232^\circ$
(3.06 a.u.). Distortion alone changes this by only a few per cent, in
opposite directions for the two projectiles: the electron DWBA has
12.0 a.u.\ at $53^\circ$ and 3.19 a.u.\ at $230^\circ$, the positron DWBA
12.7 a.u.\ at $51^\circ$ and 2.94 a.u.\ at $236^\circ$. The main difference
between electrons and positrons comes from PCI. For electrons the classical
correction pushes the binary peak out to $66^\circ$ (11.6 a.u.) and raises
the recoil peak by about 30\%, to 4.21 a.u.\ at $223^\circ$. For positrons it
pulls the binary peak in to $43^\circ$ (13.1 a.u.) and lowers the recoil
peak by about 20\%, to 2.30 a.u.\ at $257^\circ$.

\begin{figure}
\centering
\includegraphics[width=\textwidth]{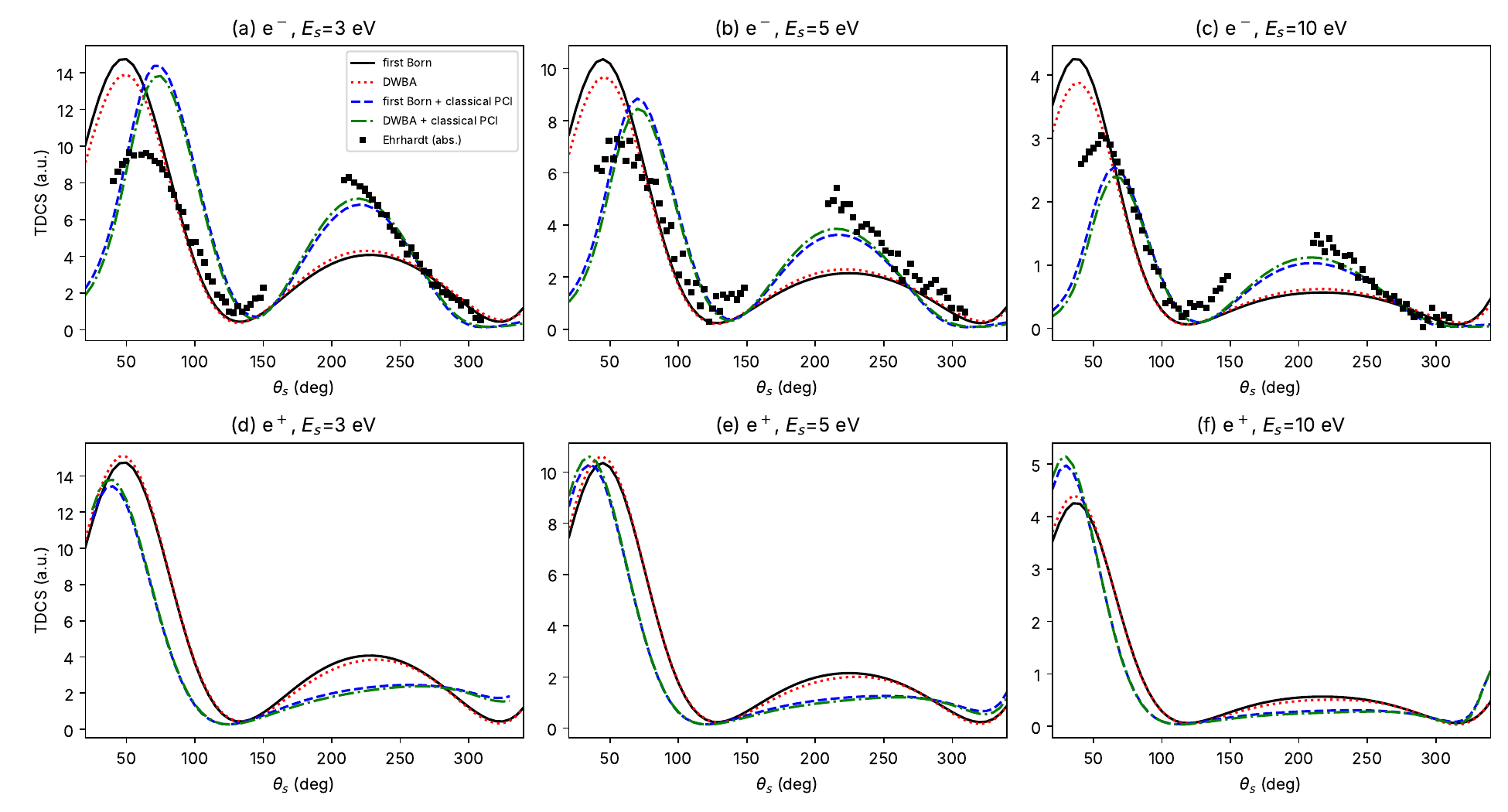}
\caption{\label{fig:h150}TDCS for (a)--(c) electron and (d)--(f) positron
impact on H(1s), $E_0=150$ eV, $\theta_f=4^\circ$, $E_s=3$, 5 and 10 eV.
Black solid: first Born; red dotted: DWBA; blue dashed: classically corrected
first Born; green dash-dotted: classically corrected DWBA. Squares: absolute
measurements of Ehrhardt and co-workers as shown in \cite{curran91}, restored
to their absolute scale.}
\end{figure}

\paragraph{Lower impact energies.}\label{sec:lowE}
To find where the method stops working we have repeated the hydrogen
calculation at $E_0=150$ eV, $\theta_f=4^\circ$, $E_s=3$, 5 and 10 eV, where
absolute measurements of Ehrhardt and co-workers are available
\cite{curran91}, and at $E_0=54.4$ eV, $E_s=5$ eV, the kinematics of
\cite{roder94}. At 150 eV equation~(\ref{eq:rf0}) gives $r_f(0)=2.90$, 2.81
and 2.62 a.u.\ for the three ejected energies, somewhat smaller than $1/K$
(3.2 a.u.\ at $E_s=5$ eV). Figure~\ref{fig:h150} compares the results with the
data. The classical correction improves the recoil lobe substantially for all
three energies: the recoil peak moves from $225^\circ$, $222^\circ$ and
$217^\circ$ (DWBA) to $219^\circ$, $215^\circ$ and $209^\circ$, close to the
measured $212^\circ$--$216^\circ$, and its height rises from 4.3, 2.3 and
0.62 a.u.\ to 7.1, 3.9 and 1.12 a.u., against about 8.3, 5.4 and 1.5 a.u.\
measured. In the binary lobe, however, the correction now overshoots. The
uncorrected peak lies at $38^\circ$--$49^\circ$, inside the measured
position of about $52^\circ$--$56^\circ$, while the corrected peak lies at
$66^\circ$--$73^\circ$, outside it; and at $E_s=3$ and 5 eV the binary peak is
some 15\%--55\% higher than measured both with and without the correction. At
54.4 eV the method fails: for electron impact the shooting procedure finds no
trajectory connecting the reaction zone with the detected values over the
whole binary lobe and near the projectile direction, and where it does
converge the shifts are large (a 5 eV electron detected in the recoil lobe
left the zone with about 2 eV). Here $k_fr_f(0)\approx3$ and $k_f/k_s=2.7$,
and the separation into a short ionizing collision followed by classical
escape is no longer meaningful. We conclude that the classical correction
is reliable at 200--250 eV, begins to overestimate the binary-peak shift at
150 eV while still describing the recoil lobe well, and is not applicable at
54.4 eV.

\subsection{Argon}
\label{sec:argon}
Argon is a favorite target for coincidence experiments, being freely available and inexpensive.
We apply the exact classical mapping to it, first at 1000 eV and then
at 200 eV in the kinematics of recent e$^\pm$ coincidence experiments
\cite{otranto10,dubois21}, with the reaction zone of section~\ref{sec:zone}. Absolute
electron-impact measurements for argon are also available at similar
energies but different kinematics \cite{stevenson05,ren11}; a comparison
with these and with the positron data is left to a separate study.
For Ar(3p) the mean orbital radius gives $r_s(0)=1.66$ a.u. In the first Born
calculations (section~\ref{sec:comp}) partial waves are summed to $l=29$ for
the ejected electron and $l=170$ for the projectile, with the Bethe high-$l$
integrals \cite{whelan86} used above $l=50$.

\subsubsection{High energy.}
\begin{figure}
\centering
\includegraphics{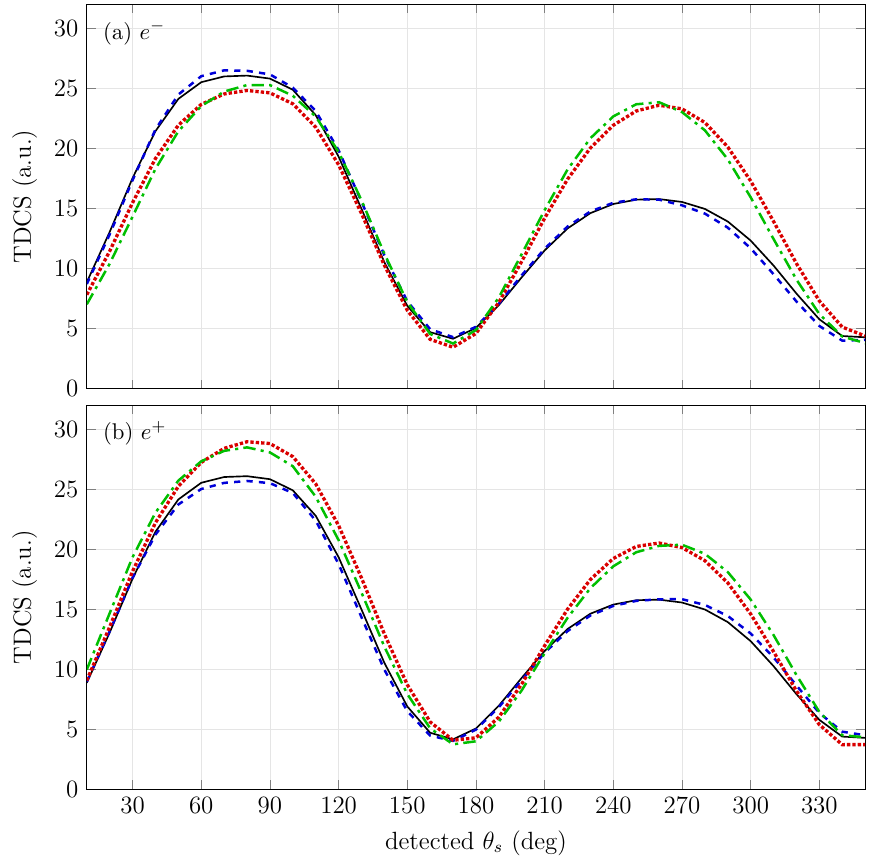}
\caption{\label{fig:ar1000}TDCS for e$^\pm$ + Ar(3p), $E_0=1000$ eV,
$E_s=5$ eV, $\theta_f=3^\circ$, for (a) electron and (b) positron impact.
Black solid: first Born; blue dashed: classically corrected Born; red dotted: DWBA at the detected
kinematics; green dash-dotted: classically corrected DWBA. Shown for $10^\circ\le\theta_s\le350^\circ$.}
\end{figure}
 
Figure~\ref{fig:ar1000} shows the first Born and DWBA TDCS, with and without the classical correction, at
$E_0=1000$ eV, $E_s=5$ eV, $\theta_f=3^\circ$, where equation~(\ref{eq:rf0})
gives $r_f(0)=7.96$ a.u.\ (section~\ref{sec:zone}). The classically corrected Born curves differ from Born by only a
few per cent for both projectiles, and the same holds for the classically corrected DWBA against the
DWBA.
In the binary lobe the DWBA is within about 5--10\% of first Born for both
projectiles (24.8 a.u.\ for electrons and 29.0 a.u.\ for positrons at
$80^\circ$, against 26.1 a.u.). The recoil lobe is different. At
$260^\circ$ the DWBA is about 50\% above first Born for electrons and about
30\% above for positrons (23.6 and 20.5 a.u., against 15.8 a.u.). The
distortion of the ejected electron and projectile waves in the recoil region
has therefore not died out at 1 keV, and the TDCS does not yet reduce to
first Born there. At this energy, however, the classical (PCI) correction is too small to be experimentally distinguishable.
In pursuit of a kinematical regime where PCI effects are more noticeable we lowered the impact energy to
200 eV.
 
\subsubsection{Choice of $r_f(0)$.}\label{sec:rf0}
For $E_0=200$ eV, equation~(\ref{eq:rf0}) gives $r_f(0)=3.76$ a.u. at
$E_s=3.1$ eV and $3.64$ a.u. at $E_s=5$ eV. At $\theta_f=3^\circ$ the range
$1/K$ of the first Born interaction is $3.7$ and $3.5$ a.u. for the two
ejected energies, essentially the same. For a positron the same construction
with a repulsive ion gives $r_f(0)=3.11$ a.u. at $E_s=5$ eV; as stated in
section~\ref{sec:zone} we use the electron value, 3.64 a.u., for both
projectiles. The choice
matters, as table~\ref{tab:arrf0} shows: the angular shifts fall roughly as
$1/r_f(0)$, while the energy shifts near $\theta_s=0$ fall considerably faster; taking $r_f(0)=r_s(0)$ leaves no consistent trajectory near
$\theta_s=0$.
The TDCS is therefore sensitive to $r_f(0)$; as explained in
section~\ref{sec:zone}, it is fixed by equation~(\ref{eq:rf0}) for every
case and is not adjusted. With this prescription the hydrogen calculation of
section~\ref{sec:hydrogen} reproduces the measured peak positions and most of
the recoil enhancement, and the value obtained there, 3.54 a.u., is close to
that chosen empirically for helium by Klar \etal \cite{klar86}.
Varying $r_f(0)$ by about $\pm30\%$ about the prescribed value (from 3.0 to
4.5 a.u.) moves the electron-impact classically corrected Born binary peak for hydrogen by about
$3^\circ$ (from $67.8^\circ$ to $61.7^\circ$), leaves the recoil peak at
$224^\circ$, and changes the peak heights by at most 6\%. For positron impact
the peaks move by at most $4^\circ$ and their heights change by at most 7\%.
For electrons all three values place both peaks within the experimental
uncertainty, so the conclusions do not depend on the precise value of
$r_f(0)$.

\begin{table}
\caption{\label{tab:arrf0}Dependence of the electron-impact shifts
$\Delta X=X(0)-X(\infty)$ on $r_f(0)$ for Ar at $E_0=200$ eV, $E_s=3.1$ eV,
$\theta_f=3^\circ$, $r_s(0)=1.66$, exact classical trajectories. Energies in eV.
The first row is the value given by equation~(\ref{eq:rf0}); the rows at
7.00 and 12.70 a.u.\ are a sensitivity test only, and all results in this
paper use the prescribed value.}
\begin{indented}
\item[]\begin{tabular}{@{}rrrrrrr}
\br
 & \centre{3}{$\theta_s=0^\circ$} & \centre{3}{$\theta_s=60^\circ$}\\
$r_f(0)$ & $\Delta E_f$ & $\Delta E_s$ & $\Delta\theta_s$ & $\Delta E_f$ & $\Delta E_s$ & $\Delta\theta_s$\\
\mr
 3.76 & $-11.02$ & 5.31 & $-0.89$ & $-2.04$ & 0.52 & $-7.88$\\
 7.00 & $-2.90$ & 1.69 & $-0.36$ & $-0.75$ & 0.32 & $-3.95$\\
12.70 & $-1.03$ & 0.71 & $-0.18$ & $-0.31$ & 0.18 & $-2.15$\\
\br
\end{tabular}
\end{indented}
\end{table}
\FloatBarrier

At $r_f(0)=3.76$ the exact and first-order results no longer agree as they did
for helium at 600 eV: at $\theta_s=60^\circ$ the exact $\Delta E_f$ is
$-2.04$ eV against $-1.11$ eV in first order, and $\Delta E_s$ is $0.52$
against $0.23$ eV. At this energy the exact treatment is needed.

\paragraph{Zone values.}
Table~\ref{tab:arzone} gives, for $E_s=5$ eV ($E_f=179.24$ eV) and
$\theta_f=3^\circ$, the reaction-zone energies and angles that reproduce the
detected values exactly, for electron and positron impact. Using
$r_f(0)=1/K=3.54$ a.u. instead changes these by less than about 1 eV and a
few tenths of a degree (at $\theta_s=0$ the electron-impact $E_s(0)$ becomes
11.75 eV instead of 11.29 eV).

\begin{table}
\caption{\label{tab:arzone}Reaction-zone values reproducing the detected
kinematics $E_0=200$ eV, $E_s=5$ eV, $E_f=179.24$ eV, $\theta_f=3^\circ$ for
Ar(3p), with $r_s(0)=1.66$ and $r_f(0)=3.64$ a.u. Energies in eV, angles in degrees.}
\begin{indented}
\item[]\begin{tabular}{@{}rrrrrrrr}
\br
 & \centre{3}{$e^-$} & & \centre{3}{$e^+$}\\
$\theta_s$ & $E_f(0)$ & $E_s(0)$ & $\theta_s(0)$ & & $E_f(0)$ & $E_s(0)$ & $\theta_s(0)$\\
\mr
  0 & 166.7 & 11.29 & 359.1 & & 190.3 & 0.12 &   1.6\\
 30 & 171.0 &  8.60 &  22.5 & & 184.0 & 3.11 &  37.8\\
 60 & 177.2 &  5.50 &  52.8 & & 179.7 & 4.98 &  66.2\\
 90 & 180.5 &  4.36 &  85.4 & & 177.5 & 5.73 &  94.0\\
120 & 181.9 &  4.03 & 117.4 & & 176.4 & 6.01 & 122.3\\
180 & 182.7 &  3.91 & 180.1 & & 175.8 & 6.12 & 179.9\\
240 & 181.7 &  4.07 & 242.9 & & 176.6 & 5.97 & 237.4\\
270 & 180.0 &  4.49 & 275.1 & & 177.9 & 5.63 & 265.6\\
300 & 176.2 &  5.94 & 307.7 & & 180.4 & 4.72 & 293.4\\
330 & 169.7 &  9.37 & 336.7 & & 185.2 & 2.53 & 322.3\\
\br
\end{tabular}
\end{indented}
\end{table}

For electron impact, a slow electron detected close to the fast one was
emitted closer to it and with more energy (11.3 eV at $\theta_s=0$), and
has been decelerated and pushed away by the e$^-$--e$^-$ repulsion; on the
far side it was emitted with slightly less energy (about 4 eV). The fast
electron's angle at the zone differs from $3^\circ$ by up to $0.7^\circ$, so
it cannot be held fixed. For positron impact the pattern is reversed. An
electron detected near the positron's direction left the zone almost at rest
($E_s(0)=0.12$ eV at $\theta_s=0$) and was dragged out by the positron. This
is the electron-capture-to-continuum region, where the Gamow factor
diverges; here the classical mapping remains finite, although
near $\theta_s\approx\theta_f$ the solution need not be unique and our theory becomes unreliable.

\paragraph{Screening of the ion.}
For hydrogen the residual ion is a bare proton. For argon the reaction zone
lies partly inside the electron cloud of Ar$^+$: from the Hartree--Fock
orbitals of \cite{hf} the charge $Z(r)=-rV(r)$ seen by an electron is 1.63
at $r_s(0)=1.66$ a.u.\ and 1.01 at $r_f(0)=3.64$ a.u., and the enclosed
charge that determines the force is 3.7 and 1.1. To test the effect we
repeated the argon calculation at 200 eV with the Coulomb potential $-Z/r$
replaced by the Hartree--Fock potential $-Z(r)/r$ of Ar$^+$ for both
particles, the zone values being defined as before but with $E_s(0)$ the
total energy in the screened potential. The zone values change by less than
0.4 eV and $0.2^\circ$ for $20^\circ\le\theta_s\le330^\circ$, the binary and
recoil peaks of the classically corrected first Born and DWBA TDCS move by
less than $1^\circ$ for both projectiles, and the TDCS changes by at most 5\%
(first Born) and 10\% (DWBA, at $20^\circ$ and $330^\circ$, closest to the scattered
projectile). The deeper potential near the zone is felt only briefly, while
the energy and angle exchange that produces PCI takes place at larger
distances where the ion is effectively a unit charge. Using an unscreened
ion is therefore adequate here.

\subsubsection{Corrected cross sections.}
\begin{figure}
\centering
\includegraphics{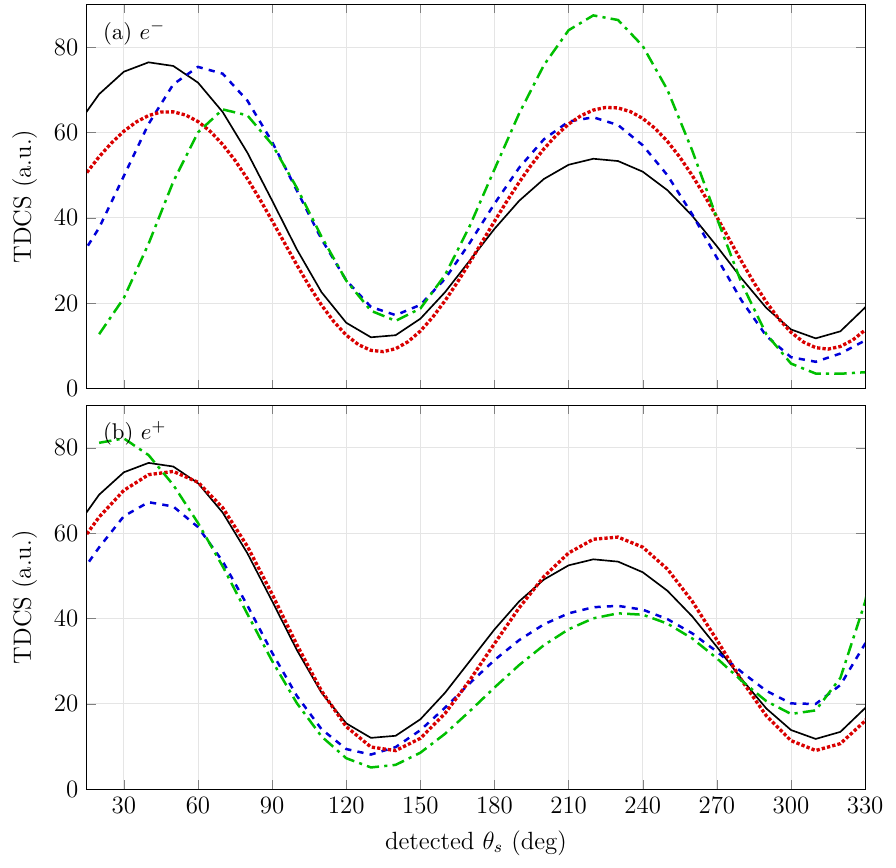}
\caption{\label{fig:ar200}TDCS for e$^\pm$ + Ar(3p), $E_0=200$ eV,
$E_s=5$ eV, $\theta_f=3^\circ$, as a function of the detected ejection
angle, for (a) electron and (b) positron impact. Black solid: first Born at
the detected kinematics (the same in both panels); blue dashed: first Born at
the reaction-zone values (section~\ref{sec:zone}); red dotted: DWBA at the
detected kinematics; green dash-dotted: DWBA at the reaction-zone values.}
\end{figure}

Figure~\ref{fig:ar200} shows the TDCS for $E_0=200$ eV, $E_s=5$ eV,
$\theta_f=3^\circ$. The first Born result at the detected values (the same
for both projectiles) has its binary peak along the momentum transfer
($\theta_K=42^\circ$) and its recoil peak along $-{\bi K}$. For each detected
angle we evaluate the first Born TDCS (section~\ref{sec:comp}) at the zone
values of table~\ref{tab:arzone}, computed on a $10^\circ$ grid. We show only
$15^\circ\le\theta_s\le330^\circ$: closer to the scattered projectile
($\theta_f=3^\circ$) the positron and the ejected electron leave together, the
classical solution need not be unique, and the theory is unreliable.

Because the Born amplitude is identical for the two projectiles, all the
differences between the first Born curves in the two panels of
figure~\ref{fig:ar200} come from the classical mapping.
\begin{itemize}
\item In the binary lobe the electron-impact peak moves from $42^\circ$ to
about $60^\circ$ with almost unchanged height, while the positron peak
stays at the momentum-transfer direction and falls by about 12\%.
\item The recoil peak rises by about 18\% for electrons and falls by about
20\% for positrons.
\item The largest effect is near the projectile direction
($\theta_s\approx300^\circ$--$330^\circ$). For electrons the TDCS falls to about
half the Born value, as repulsion clears the region around the scattered
electron. For positrons it rises to 34 a.u. at $330^\circ$, against 19 in
Born. Here a 5 eV electron detected near the positron left the zone with
much less energy (2.5 eV at $330^\circ$, falling towards zero as
$\theta_s$ approaches the positron direction) and was drawn out by it. This is the classical
counterpart of electron capture to the continuum, but unlike the Gamow
factor it stays finite.
\item Away from the projectile ($\theta_s\approx120^\circ$--$200^\circ$) the
shifts are below 1 eV and $3^\circ$ and the first Born curves differ mainly in
magnitude.
\end{itemize}

\begin{figure}
\centering
\includegraphics[width=\textwidth]{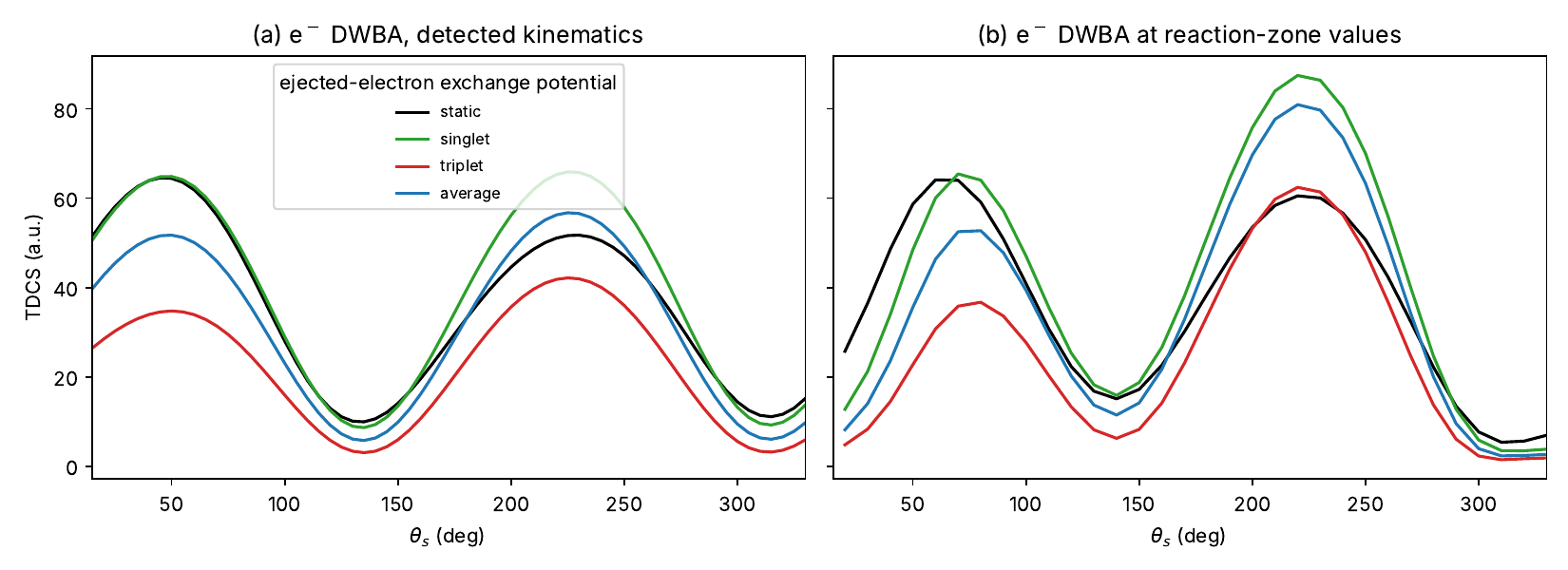}
\caption{\label{fig:exch}Electron impact on Ar(3p), $E_0=200$ eV, $E_s=5$ eV,
$\theta_f=3^\circ$: DWBA (a) at the detected kinematics and (b) at the
reaction-zone values, with the ejected electron moving in the static
potential of the ion alone (black), or with the singlet (green), triplet
(red) or averaged (blue) local exchange potential added.}
\end{figure}

\paragraph{DWBA.}
For both projectiles the slow ejected electron is described in the static
potential of the ion plus the singlet local exchange potential, so the
electron and positron DWBA differ only through the projectile charge, which
fixes the sign of the static distorting potential, and through the exchange
amplitude, which changes the electron TDCS by less than 0.5\%. The choice of
exchange potential for the slow electron matters, however, and we have
examined it in detail. Figure~\ref{fig:exch} shows the electron DWBA at
200 eV, at the detected kinematics and at the reaction-zone values, with
four choices for the ejected electron: no exchange potential (static), the
singlet and triplet local exchange potentials, and their average. The absolute
size depends strongly on the choice: the binary peak is 64.6, 64.9, 34.8 and
51.8 a.u.\ for the static, singlet, triplet and average potentials, and the
recoil peak 51.8, 65.9, 42.2 and 56.8 a.u. The effect of the classical
correction, on the other hand, is much the same for all four. The binary peak
moves out by $18^\circ$--$27^\circ$ with its height changed by at most 6\%,
the recoil peak moves in by $3^\circ$--$5^\circ$ and rises by 17\%--48\%, and
near the projectile direction ($\theta_s=320^\circ$) the TDCS falls to
0.35--0.48 of its uncorrected value. The predicted PCI signatures in the shape
of the TDCS are therefore robust, while the absolute size of the electron
TDCS for argon carries an uncertainty from the exchange potential of up to a
factor of two, consistent with the sensitivity found in
\cite{biava02,stevenson05}. The same holds at 1 keV, since the ejected electron
still has 5 eV: at $\theta_s=80^\circ$ the electron DWBA is 24.8, 14.7 and
20.7 a.u.\ with the singlet, triplet and averaged potentials (26.1 a.u.\ in
first Born), while the classical correction changes each by only 1\%--2\%. For positrons there is no such ambiguity in the
projectile channels, but the same choice enters through the ejected
electron. At the
detected kinematics both DWBA curves are close to first Born. The binary peak
is 64.8 a.u.\ at $50^\circ$ for electrons and 74.5 a.u.\ at $50^\circ$ for
positrons, against 75.6 a.u.\ in first Born at the same angle. The recoil peak
is 65.9 a.u.\ at $225^\circ$ for electrons and 59 a.u.\ at $230^\circ$ for
positrons, against 54 a.u.\ in first Born. Evaluated at the reaction-zone
values, the DWBA shows the same classical effects as first Born, applied to
a different starting distribution. For electrons the binary peak moves to
about $70^\circ$ (65.4 a.u.), the recoil peak rises by about 30\% to
87 a.u.\ at $220^\circ$, and the TDCS near the projectile
($\theta_s\approx300^\circ$--$330^\circ$) falls to 3.5--6 a.u. For positrons the binary peak moves to smaller angles, towards the
scattered positron (82 a.u.\ at $30^\circ$), the recoil
peak falls by about 30\% to 41 a.u., and the TDCS rises steeply towards the
positron direction, reaching 44 a.u.\ at $330^\circ$ against 16 a.u.\ without
the correction.

\begin{figure}
\centering
\includegraphics[width=\textwidth]{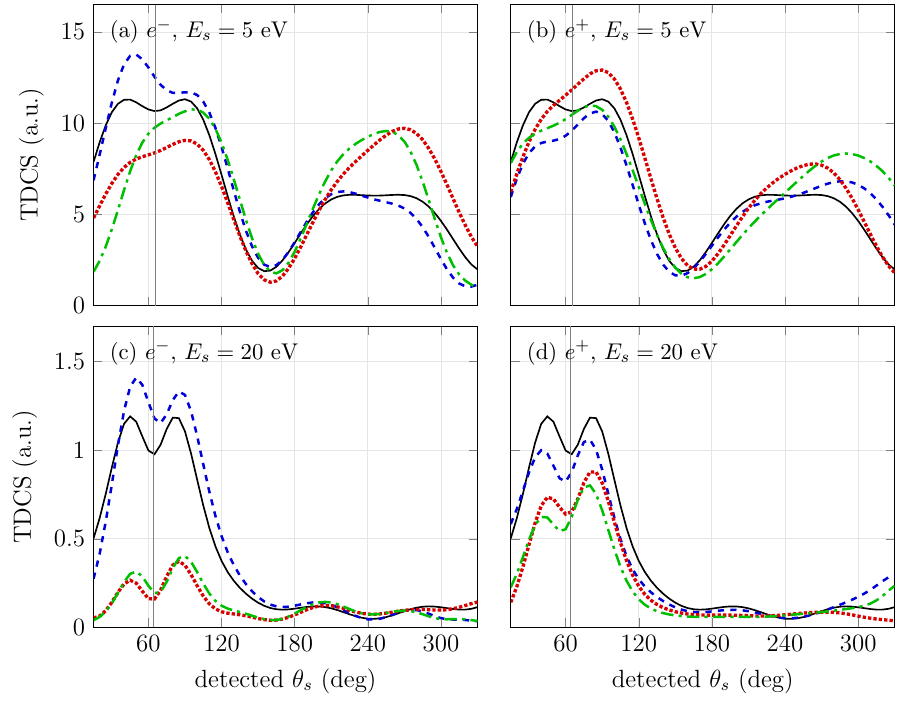}
\caption{\label{fig:ar200ridge}TDCS for e$^\pm$ + Ar(3p), $E_0=200$ eV, for
(a), (b) $E_s=5$ eV, $\theta_f=8.774^\circ$ and (c), (d) $E_s=20$ eV,
$\theta_f=18.254^\circ$, for electron (a), (c) and positron (b), (d)
impact. Black solid: first Born; blue dashed: classically corrected Born; red dotted: DWBA at the
detected kinematics; green dash-dotted: classically corrected DWBA. The thin grey vertical line marks
$\theta_K$.}
\end{figure}

The determination of the absolute size of the TDCS is experimentally extremely challenging (see for example \cite{rasch97norm}) and this will be particularly so for positron collisions. Consequently we need  to find a kinematic regime where PCI and other few-body effects manifest themselves in the shape of the cross section. For very high energies we can replace all the wave functions in (\ref{dwba4}) by plane waves to get the plane wave impulse approximation (PWIA). It is well known that for a $p$ target electron the PWIA  is exactly zero when
\begin{eqnarray}\label{bethe}
\kzero-\kf-\ks &=&\v{0}
 \end{eqnarray}
 In the  first Born this zero is replaced by a minimum (see for example the discussion in \cite{whelan12a}). We chose the kinematics so that this condition is met at $\theta_s=\theta_K$.
Figure~\ref{fig:ar200ridge} shows the TDCS for $E_0=200$ eV at two
geometries chosen so that the first Born TDCS has a minimum at the momentum
transfer direction $\theta_K$: $E_s=5$ eV, $\theta_f=8.774^\circ$
($\theta_K=65.96^\circ$) and $E_s=20$ eV, $\theta_f=18.254^\circ$
($\theta_K=63.84^\circ$).
At $E_s=5$ eV the first Born minimum at $\theta_K$ is shallow, and in the
DWBA it is washed out for both projectiles: the electron and positron DWBA
rise monotonically through $\theta_K$ to a maximum near $90^\circ$, and the
classical correction does not restore the minimum. At $E_s=20$ eV the
minimum survives in both the DWBA and the classically corrected DWBA for both projectiles, at
$55^\circ$--$65^\circ$, between two maxima near $40^\circ$--$50^\circ$ and
$80^\circ$--$90^\circ$. In this geometry the electron DWBA is about a factor of three
below first Born, the positron DWBA about 30\% below.

\subsection{Comparison with multiplicative PCI factors}
\label{sec:nee}
\begin{figure}
\centering
\includegraphics[width=\textwidth]{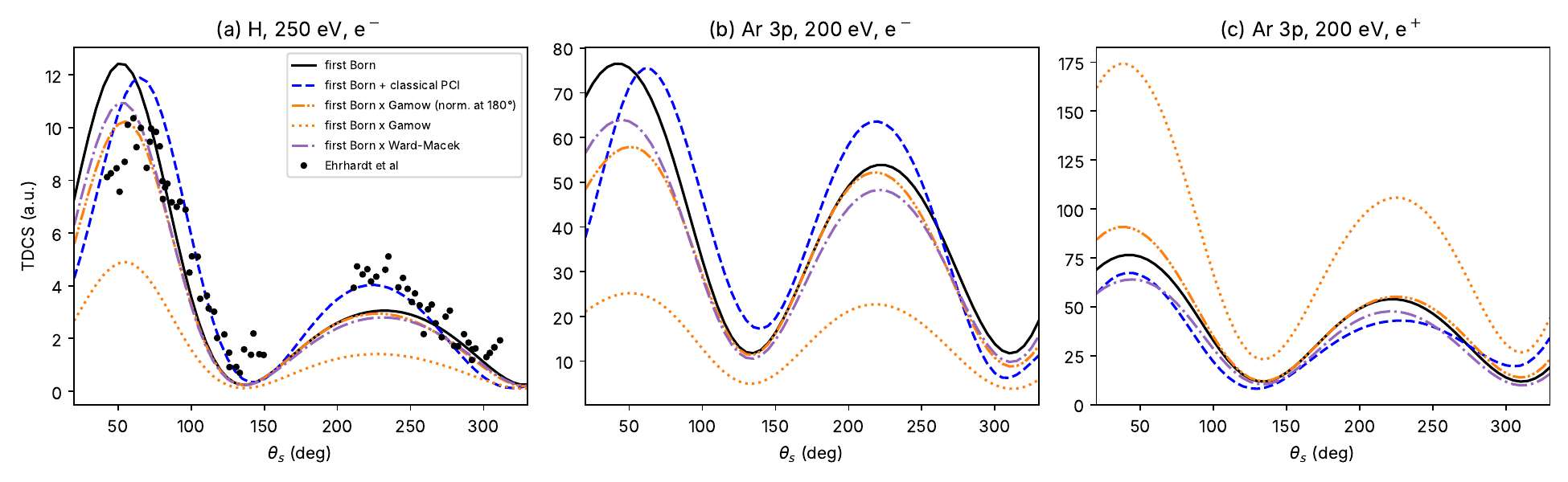}
\caption{\label{fig:nee}First Born TDCS (black solid), classically corrected
first Born (blue dashed), and first Born multiplied by the Gamow factor
normalized at $180^\circ$ (orange dash-dotted), the unnormalized Gamow factor
(orange dotted) and the Ward--Macek factor (purple dash-dotted), for (a)
e$^-$ + H(1s), $E_0=250$ eV, $E_s=5$ eV, $\theta_f=3^\circ$, with the data of
\cite{ehrhardt86}; (b) e$^-$ and (c) e$^+$ + Ar(3p), $E_0=200$ eV,
$E_s=5$ eV, $\theta_f=3^\circ$.}
\end{figure}

The usual alternative to the classical correction is to multiply the TDCS by
a factor that depends only on the relative momentum $k_{fs}=|\kf-\ks|$ of
the two outgoing particles: the Gamow factor
$N=2\pi\eta/(e^{2\pi\eta}-1)$ with $\eta=-q/k_{fs}$, either as it stands or
normalized to unity at $\theta_s+\theta_f=180^\circ$ \cite{ctw93}, or the
Ward--Macek factor \cite{ward94,ward14}, which multiplies $N$ by
$|{}_1F_1(i\eta,1,-2i)|^2$ in the high-energy form used in our code. For the
positron we have used the same expressions with $q=+1$. Figure~\ref{fig:nee}
compares the first Born TDCS multiplied by these factors with the classically
corrected first Born TDCS, for hydrogen at 250 eV and for argon at 200 eV.

The factors change the shape of the TDCS much less than the classical
correction. For hydrogen the binary peak moves from $52^\circ$ to
$55^\circ$ with the Gamow factor and to $53^\circ$ with the Ward--Macek
factor, against $65^\circ$ with the classical correction and
$64^\circ\pm5^\circ$ measured; the recoil peak moves from $232^\circ$ to
$227^\circ$ and $231^\circ$, against $224^\circ$ and $219^\circ\pm5^\circ$
measured, and its height is reduced rather than increased (2.9 and 2.8 a.u.,
against 4.0 a.u.\ classically and about 4.5 a.u.\ measured). The unnormalized
Gamow factor lowers the electron TDCS by a factor of 2.5--3 and raises the
positron TDCS by a factor of 2--2.3, so that the absolute size depends on a
normalization convention that has no physical basis. For argon at 200 eV the
pattern is the same: the electron binary peak moves to $51^\circ$ (Gamow) and
$45^\circ$ (Ward--Macek) against $62^\circ$ classically, and the recoil peak
is lowered by 3\%--10\% instead of being raised by 18\%. For positrons the normalized Gamow
factor pulls the binary peak in to $38^\circ$ and raises it by 19\%, whereas
the classical correction leaves it at the momentum-transfer direction and
lowers it by 12\%; the Ward--Macek factor gives almost the same result for
the two projectiles. A factor that depends only on $k_{fs}$ can reweight the
first Born TDCS but cannot move it in angle or energy, and it ignores the
field of the residual ion; the classical correction does both, and it is this
that moves the hydrogen peaks into agreement with experiment.

\subsection{Range of validity}
\label{sec:validity}
The classical correction rests on four assumptions, each discussed above: the
definition of the reaction zone, a classical description of the escape of
the slow electron, the distorting potentials of the underlying amplitude, and
the separation of the two outgoing particles. We collect them here, with
their consequences for the interpretation of the results.

\paragraph{The reaction zone.}
The zone is a model. It is fixed by the prescription of
section~\ref{sec:zone} and not fitted, but its size controls the magnitude of
the PCI shifts: the angular shifts fall roughly as $1/r_f(0)$ and the energy
shifts near $\theta_s=0$ faster (table~\ref{tab:arrf0}). Where it can be
tested the resulting uncertainty is modest. A $\pm30\%$ change in $r_f(0)$
moves the hydrogen peaks at 250 eV by at most $4^\circ$ and changes their
heights by at most 7\% (section~\ref{sec:rf0}), and for argon at 200 eV
replacing $r_f(0)$ by $1/K$ changes the zone values by less than about 1 eV
and a few tenths of a degree. The directions of the shifts, and hence the
qualitative differences between electron and positron impact, do not depend
on $r_f(0)$; their magnitudes do, most strongly near the projectile
direction. The predicted peak positions therefore carry an uncertainty of a
few degrees from the zone alone. At 1 keV, where equation~(\ref{eq:rf0}) and
$1/K$ differ by a factor of 3.6, the conclusion that PCI is negligible holds
for the prescribed zone only.

\paragraph{Classical escape of the slow electron.}
At the zone boundary the slow electron is not a classical particle:
$k_sr_s(0)\approx1.0$ at $E_s=5$ eV and 0.8 at $E_s=3.1$ eV. The method relies
on the PCI shifts being accumulated further out, over several $r_f(0)$, where
$k_sr_s\gg1$, and on the Sommerfeld parameter $Z/k_s$ (1.65 at 5 eV, 2.1 at
3.1 eV) not being small. The hydrogen calculations show where this ceases to
be adequate. At 250 eV the corrected peaks agree with experiment; at 150 eV
($k_fr_f(0)\approx8.7$) the recoil lobe is still well described but the
binary-peak shift is overestimated by about $10^\circ$--$20^\circ$; at
54.4 eV ($k_fr_f(0)\approx3$) no consistent classical mapping exists over the
binary lobe (section~\ref{sec:lowE}). For argon at 200 eV
$k_fr_f(0)\approx13$, as for hydrogen at 250 eV. We therefore regard the
method as quantitative at impact energies of about 200 eV and above with
ejected energies of a few eV, as giving an upper bound on the binary-peak
shift near 150 eV, and as inapplicable at energies as low as 54.4 eV.

\paragraph{Exchange potential for argon.}
The exchange amplitude changes the electron TDCS for argon at 200 eV by less
than 0.5\%, but the local exchange potential in which the slow electron moves
changes the absolute size of the DWBA by up to a factor of two
(figure~\ref{fig:exch}). The classical correction acts in much the same way
for all four potentials we have tried, so that the shape of the corrected
TDCS, the peak positions and the ratio of corrected to uncorrected TDCS are
robust. The absolute size is not: the absolute argon TDCS, and with it the
absolute ratio of electron to positron TDCS, are less certain than the shapes
and should be compared with experiment with this in mind. For hydrogen the
ejected electron moves in the field of the proton and this ambiguity does not
arise, which is why we regard hydrogen as the cleaner test of the method.

\paragraph{Positron and electron leaving together.}
When the ejected electron is detected close to the scattered positron it
leaves the zone almost at rest and is drawn out by the positron
(table~\ref{tab:arzone}). In this region the classical solution need not be
unique, the shifts are large and most sensitive to $r_f(0)$, and a classical
treatment cannot represent the quantum enhancement that produces electron
capture to the continuum when the two velocities match. In the kinematics
considered here $k_s/k_f\approx0.17$, so the velocities never match and the
cusp itself is not reached; nevertheless, for the points closest to the
projectile direction ($\theta_s\lesssim30^\circ$ and
$\theta_s\gtrsim300^\circ$) the corrected positron TDCS should be regarded as
qualitative. The rise of the positron TDCS towards the projectile direction is
a robust prediction; its magnitude is not. For this reason we show the argon
results only for $15^\circ\le\theta_s\le330^\circ$. A quantitative treatment
of this region requires the positron--electron interaction to be included in
the final-state wavefunction, as in the 3C approach \cite{bbk}.

\FloatBarrier
\section{Conclusions}
\label{sec:conclusions}
We have presented a classically augmented form of the first Born and
distorted wave Born approximations for electron and positron impact
ionization. The ionizing collision is treated quantum mechanically inside a
small reaction zone, and the subsequent motion of the scattered projectile
and the ejected electron in the field of the residual ion is followed with
exact classical trajectories, posed as a boundary value problem between the
zone and the detectors. The classical correction contains no adjustable
parameters: the reaction zone, including $r_f(0)$, is fixed by the
prescription of section~\ref{sec:zone}, and the same prescription is used
for every target, energy and projectile. Our main findings are:
\begin{itemize}
\item For helium at 600 eV the exact classical shifts agree closely with the
first-order results of Klar \etal \cite{klar86}; for argon at 200 eV they
differ by up to a factor of two, and the exact treatment is needed.
\item For the well established absolute experimental results on hydrogen
\cite{ehrhardt86} the correction moves both the binary and the recoil peak
into the experimental uncertainty of the measured positions and accounts for
most of the recoil enhancement, for both the first Born and the DWBA.
Varying $r_f(0)$ by $\pm30\%$ does not change these conclusions.
\item In the asymmetric geometries considered here distortion and exchange
change the TDCS by only a few per cent at 250 eV for hydrogen, and %
the exchange amplitude%
 by
less than 0.5\% for argon at 200 eV. The difference between electron and
positron impact is then dominated by PCI: for electrons the binary peak is
pushed away from the projectile and the recoil peak enhanced, for positrons
the binary peak is drawn towards the projectile and the recoil peak reduced.
\item Near the direction of a scattered positron the ejected electron is
dragged out of the zone almost at rest. The classical correction then
produces a strong but finite enhancement, the classical counterpart of
electron capture to the continuum, where the Gamow factor diverges.
\item For argon at 1 keV the classical correction is only a few per cent and
the binary lobe is close to first Born, but the recoil lobe remains well
above first Born: distortion of the ejected electron and projectile waves
has not yet died out at this energy.
\item In Bethe-ridge geometries for argon at 200 eV the first Born minimum
at the momentum-transfer direction is washed out at $E_s=5$ eV but survives
at $E_s=20$ eV in the DWBA and the classically corrected DWBA for both
projectiles. Such features of the shape of the TDCS do not require an
absolute normalization of the measurements and offer a practical test of the
theory for positron impact.
\item Multiplying the first Born TDCS by the Gamow or Ward--Macek factor
changes its shape much less than the classical correction and does not move
the hydrogen peaks into agreement with experiment; the unnormalized Gamow
factor changes the absolute size by a factor of 2--3.
\item The PCI signatures predicted for argon (outward shift of the electron
binary peak, enhancement of the recoil peak, suppression near the projectile)
are insensitive to the choice of exchange potential for the ejected electron
and to screening of the ion, although the absolute size of the electron TDCS
depends on the exchange potential by up to a factor of two.
\item For hydrogen at 150 eV the correction still describes the recoil lobe
well but overestimates the shift of the binary peak, and at 54.4 eV the shooting finds no
consistent classical mapping over the binary lobe. The method is
therefore limited to intermediate and high impact energies.
\end{itemize}
Coincidence measurements for electrons and positrons at the same kinematics,
which are now becoming possible, would provide a direct test of these
predictions.

The approach has clear limitations. The reaction zone is a model: it is
fixed rather than fitted, but the results depend on it, most strongly near
the projectile direction. The classical description of the escape requires
the outgoing particles to be fast compared with the scale of the zone, and it
breaks down when the ejected electron and a scattered positron leave
together, where the classical solution need not be unique; this region needs
a different treatment. The absolute size remains that of the underlying
amplitude, and for argon the DWBA amplitude depends on the choice of exchange
potential. %
These limitations, and their consequences for the interpretation of the
results, are set out in section~\ref{sec:validity}.%
 Against these, the method has two advantages over approaches in
which the final-state interaction is built into the wavefunction. It
separates PCI from the ionization amplitude, so that the effect of PCI on
shape and size can be identified directly, for electrons and positrons on the
same footing. And it can be added, unchanged and at little cost, to any
ionization amplitude for any target, including the more elaborate
amplitudes of the methods discussed in the introduction.

\section*{Dedication}
This paper is dedicated to the memory of Lorenzo Avaldi, who did so much to develop the experimental study of coincidence processes.

\section*{Data availability statement}
The data that support the findings of this study are openly available as
ancillary files of arXiv:2612.09922 (https://arxiv.org/abs/2612.09922).%

\section*{References}
\bibliographystyle{iopart-num}
\bibliography{pci.bib}

\begin{thebibliography}{10}
\bibitem{notation}
We are using the notation {$A(nl)$} to mean the ionization of the $n,l$
  electron from atom {$A$}. For example, {$Ne(2p)$} represents the processes:
  {$e^\pm+ Ne(1s^2,2s^2,2p^6)\rightarrow e^\pm + e^- + Ne^+(1s^2,2s^2,2p^5)$}
\end{thebibliography}

\end{document}